\documentclass[aps,prd,twocolumn,superscriptaddress,longbibliography,floatfix,nofootinbib,10pt]{revtex4-2}

\usepackage{graphicx}
\usepackage{xcolor}
\usepackage{amsmath,amsfonts,amssymb}
\usepackage[colorlinks]{hyperref}
\usepackage{bm}
\usepackage{slashed}
\usepackage{orcidlink}

\hypersetup{colorlinks=true, linkcolor=violet, citecolor=violet, filecolor=violet, urlcolor=violet}

\newcommand{\chib}{\bar\chi}
\newcommand{\sigSI}{\sigma_{\chi N}}

\begin{document}

\title{Supernova 1987A strongly constrains light dark matter-nucleon scattering}

\author{Jayden L.~Newstead \orcidlink{0000-0002-8704-3550}}
\email{jnewstead@unimelb.edu.au}
\affiliation{ARC Centre of Excellence for Dark Matter Particle Physics,\\
School of Physics, The University of Melbourne, Victoria 3010, Australia}

\date{\today}

\begin{abstract}
The cooling rate of SN1987A provides a sensitive probe of new light particles coupled to the Standard Model. If dark matter scatters from nucleons, then the proto-neutron star could radiate light dark matter pairs.  Using the leading production channel, we show that this mechanism can place strong constraints on the spin-independent dark matter-nucleon cross section at MeV masses. We find that cross sections down to $\sigma_{\chi N} \simeq 4 \times 10^{-48}~{\rm cm^2}$ can be probed for Dirac-fermion dark matter with $m_\chi \sim 1$~MeV, coupled via a heavy scalar mediator. This is far below the reach of future direct-detection experiments and complements bounds from kaon decays, which exclude larger cross sections where trapping precludes the supernova bound.  This mechanism can be used to constrain models of dark matter produced by freeze-in, which are otherwise difficult to test.
\end{abstract}

\maketitle


\section{Introduction}

Dark matter (DM) direct-detection experiments have become very sensitive to DM-nucleon scattering for masses above a few GeV, but they rapidly lose sensitivity at smaller masses. Various techniques have been leveraged to address this shortcoming, including ultra-low threshold detectors~\cite{CRESST:2019jnq, SuperCDMS:2020aus, Essig:2022dfa, Dent:2025condensed}, the Migdal effect~\cite{Ibe:2017yqa, Dolan:2017xbu, Bell:2019egg, XENON:2019zpr}, and cosmic-ray boosting~\cite{Bringmann:2018cvk, Ema:2018bih, Cappiello:2019qsw, Dent:2019krz}. Alas, viable models of DM produced via freeze-in still remain orders of magnitude below these constraints~\cite{Bhattiprolu:2022sdd, CoxDolanWood, CoxDolanHiskens}.

For MeV-scale DM, stronger constraints can be found from complementary probes, such as production during the early universe~\cite{Boehm:2013jpa, Sabti:2019mhn}, beam dumps~\cite{Batell:2009di, Batell:2014yra, MiniBooNEDM:2018cxm, Dutta:2023fij}, and supernovae~\cite{ChangEssigMcDermott, Mahoney:2017jqk, DeRocco:2019jti, Sung:2021swd}. These treatments are often model dependent and cannot be interpreted generically as a constraint on DM-nucleon scattering. Recent effective field theory treatments, however, have been used to place strong, irreducible model-independent constraints on DM scattering using big-bang nucleosynthesis (BBN) and rare kaon decays~\cite{CoxDolanWood,CoxDolanGhosh}. 

For some models, the production of dark sector particles in SN1987A is among the most sensitive probes available. At the temperatures reached in a proto-neutron star, feebly coupled states with masses up to $\sim$100~MeV can be produced and escape. This carries away energy that would otherwise have gone into neutrinos, shortening the neutrino burst observed from SN1987A~\cite{RaffeltBook}.  This argument has long been used to constrain light scalars that couple to nucleons~\cite{DevMohapatraZhang, HardySokolovStubbs, Joseph2026} and axions~\cite{Turner:1991ax, Keil:1996ju, RaffeltReview, Carenza:2020cis, Choi:2021ign, Ho:2022oaw}. 

Supernova constraints have also been applied to DM coupled to leptons~\cite{Dreiner2013, Manzari:muonic}, or to the Standard Model through a light dark photon~\cite{ChangEssigMcDermott, Mahoney:2017jqk, DeRocco:2019jti, Sung:2021swd} (which itself can be produced in the supernova). Recently, it was applied to DM that is absorbed by nucleons through charged- and neutral-current interactions~\cite{Lin:2025mez,BellNewsteadVerde}. However, a treatment where DM couples to nucleons through a contact interaction has yet to be considered.

\begin{figure*}[t]
\centering
\includegraphics[width=0.6\textwidth]{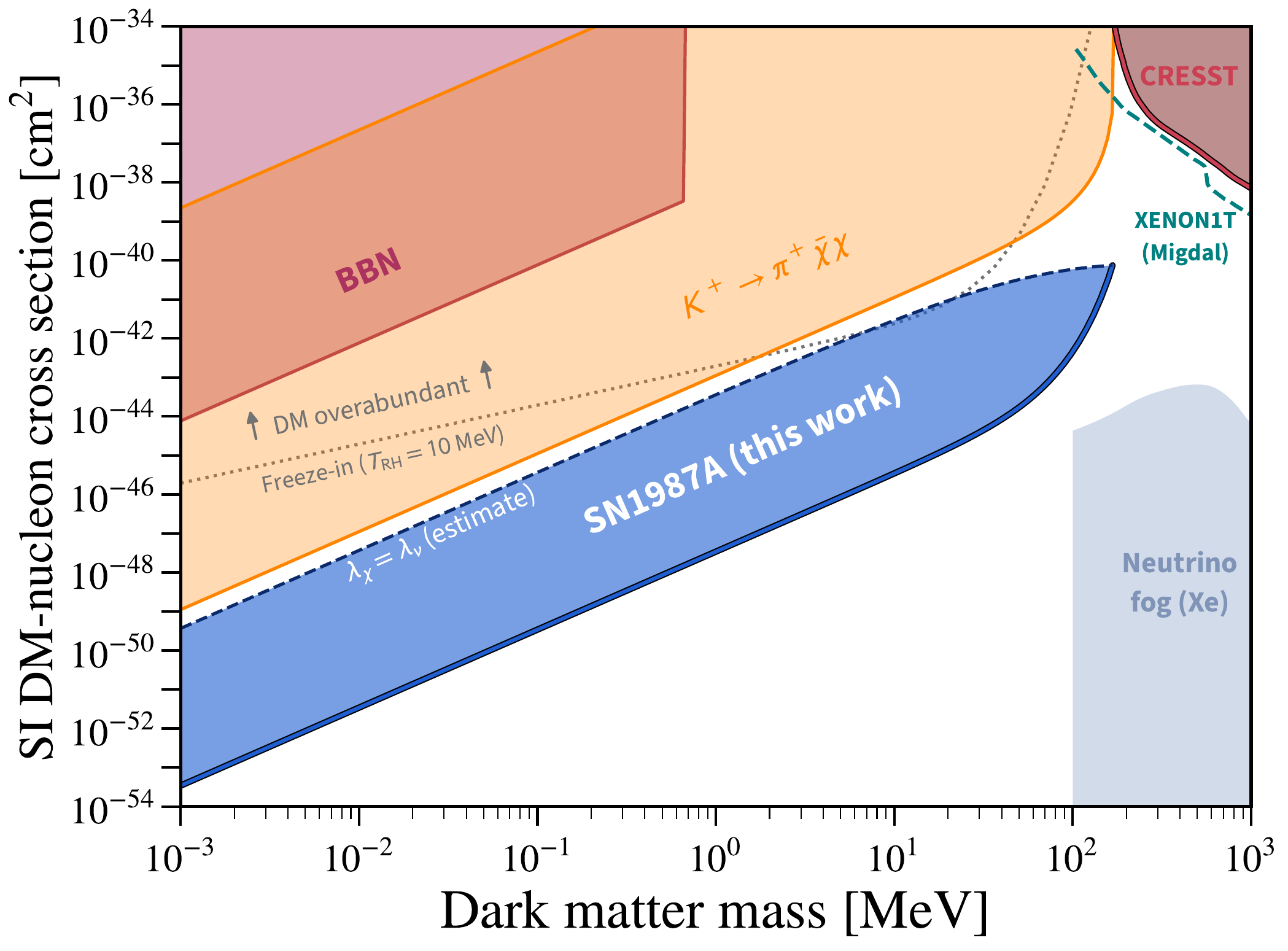}
\caption{Constraints on the spin-independent DM-nucleon cross section for a Dirac fermion with a heavy scalar mediator.  The blue band is our SN1987A exclusion for the contact operator of Eq.~(\ref{eq:operator}).  Its lower edge (solid) is the cooling bound, while its upper edge (dashed) is where DM scatters as often as neutrinos, estimating where trapping begins.  The BBN and $K^+ \rightarrow \pi^+ \bar\chi\chi$ constraints, and the freeze-in line (dotted), are from Ref.~\cite{CoxDolanWood} (quark-coupled case). The direct-detection limits and neutrino fog are from Ref.~\cite{OHarePlots}.}
\label{fig:limits}
\end{figure*}

In this paper, we show that SN1987A sets the strongest bounds on canonical spin-independent DM-nucleon interactions, far beyond any other method. To illustrate this, we present a simple treatment of this constraint, using the leading production channel, applied to the scalar-coupled case (see Fig.~\ref{fig:limits} for the main result). A more complete treatment will give a stronger constraint and can be applied to a more complete set of DM-nucleon interactions. 


\section{Dark Matter Emission from a Supernova Core}
\label{sec:emission}

We consider a Dirac fermion $\chi$ that couples to nucleons through
\begin{equation}
\mathcal{L} = f_N \, (\chib\chi)(\bar{N}N),
\label{eq:operator}
\end{equation}
which generically arises from the exchange of a scalar mediator that is heavy compared to the momentum transfer.  We assume no isospin violation, so that the couplings to protons and neutrons are equal, $f_p = f_n \equiv f_N$ (as we discuss below, this is a conservative choice).  This interaction is probed by spin-independent direct detection, where the cross section is
\begin{equation}
\sigSI = \frac{\mu_{\chi N}^2 \, f_N^2}{\pi},
\label{eq:sigma} 
\end{equation}
where $\mu_{\chi N}$ is the DM-nucleon reduced mass.  For the light-DM regime relevant here, $m_\chi \ll m_N$, leading to the cross section scaling as $\sigSI \propto m_\chi^2$, for constant $f_N$.

The nucleon bremsstrahlung production process, $NN \rightarrow NN\chib\chi$, suffers from a suppression~\cite{CoxDolanHiskens}. Its leading contribution cancels when the initial and final state radiation diagrams are included, reducing the rate by a factor of order $T^2/m_N^2$. Therefore, due to the significant density of pions in the supernova core~\cite{ForeReddy}, pion conversion becomes the leading emission process\footnote{In neutron-rich matter the abundances of $\pi^0$ and $\pi^+$ are suppressed and therefore we will ignore the equivalent processes involving them~\cite{ForeReddy}.}:
\begin{equation}
\pi^- + p \rightarrow n + \chib + \chi.
\label{eq:process}
\end{equation}
Pion conversion was studied as a supernova energy-loss process by Turner, both for wrong-helicity Dirac neutrinos and for axions~\cite{Turner:1991ax}. For axions, this process can be the leading emission channel, exceeding nucleon bremsstrahlung~\cite{Carenza:2020cis, Choi:2021ign, Ho:2022oaw}.  While DM emission during pion conversion suffers a similar suppression to the nucleon bremsstrahlung case, we will find the cancellation is not as severe.

Following Ref.~\cite{CoxDolanHiskens} we equate the emission amplitude for the production of $\chib\chi$ pairs to that for the production of a scalar, $S$, coupled to $\bar{N}N$ with unit strength, multiplied by a factor:
\begin{equation}
\mathcal{M}_{\pi^- p \rightarrow n \chib\chi}
  = f_N \, \big[ \bar{u}(p_1) \, v(p_2) \big] \;
    \mathcal{M}_{\pi^- p \rightarrow n S}(q),
\end{equation}
where $q = p_1 + p_2$ is the sum of the momenta of the $\chib\chi$ pair. Summing over spins this gives
\begin{equation}
\sum_{\chi \, {\rm spins}} \big| \mathcal{M}_{\pi^- p \rightarrow n \chib\chi} \big|^2
  = 2 f_N^2 \;  (m_{12}^2 - 4m_\chi^2) \; \big| \mathcal{M}_{\pi^- p \rightarrow n S} \big|^2 ,
\end{equation}
where $q^2=m_{12}^2$ is the invariant mass squared of the $\chib\chi$ pair.  The three-body phase space factorises into the two-body phase space for the emission of $S$ with mass $m_{12}$, an integral over $m_{12}^2$, and the two-body phase space of the pair, which integrates to $\beta_\chi/8\pi$ with $\beta_\chi = (1 - 4m_\chi^2/m_{12}^2)^{1/2}$.  The cross section is therefore
\begin{equation}
\sigma_{\pi^- p \rightarrow n \chib\chi} = f_N^2 \int \frac{dm_{12}^2}{\pi} \, \frac{m_{12}^2 \, \beta_\chi^3}{8\pi} \; \sigma_{\pi^- p \rightarrow n S}(m_{12}),
\label{eq:factorization}
\end{equation}
where $m_{12}$ runs from $2m_\chi$ to $\sqrt{s_{\pi N}} - m_N$, and $\sqrt{s_{\pi N}}$ is the centre-of-mass energy of the pion and proton. This reduces the problem to the emission of a scalar, which has been studied in the nucleon bremsstrahlung case~\cite{DevMohapatraZhang, Joseph2026, HardySokolovStubbs}. Using the pseudovector pion-nucleon coupling of chiral perturbation theory~\cite{Scherer:2012xha}, the matrix element for scalar emission is
\begin{equation}
\mathcal{M}_{\pi^- p \rightarrow n S} = \frac{g_A}{\sqrt{2} f_\pi} \; \bar{u}(p') \left[ c_0 + c_1 \, \slashed{q} \right] \gamma_5 \, u(p),
\label{eq:amplitude}
\end{equation}
where $p$ and $p'$ are the momenta of the incoming proton and outgoing neutron, respectively, and
\begin{eqnarray}
c_1 & = & 2 m_N \left( \frac{1}{2 p' \! \cdot q + q^2} - \frac{1}{2 p \cdot q - q^2} \right), \\
c_0 & = & 2 + 2 m_N c_1.
\end{eqnarray}
Summing over final spins and averaging over initial spins gives
\begin{equation}
\begin{split}
\overline{|\mathcal{M}_{\pi^- p \rightarrow n S}|^2} = {} & \frac{g_A^2}{f_\pi^2} \Big\{ - \tfrac{1}{2} c_0^2 \, t \\
& + 2 m_N c_0 c_1 \left( p\cdot q - p' \cdot q \right) \\
& + c_1^2 \big[ 2 (p \cdot q)(p' \cdot q) - m_{12}^2 \big( 2 m_N^2 - \tfrac{1}{2} t \big) \big] \Big\},
\end{split}
\label{eq:Msq}
\end{equation}
with $t = (p - p')^2$.  The two diagrams partially cancel, and the rate falls as $1/m_N^2$.  This cancellation is spoiled when isospin is violated, i.e., $f_p \neq f_n$. Therefore, in choosing to only consider the isospin-conserving case, we will derive conservative bounds.

The energy-loss rate per unit mass is found by folding the cross section with the particle densities,
\begin{equation}
\epsilon = \frac{n_{\pi^-} \, n_p}{\rho} \, \Big\langle \sigma \, v \, E_{\chib\chi} \, (1 - f_n) \Big\rangle,
\label{eq:emissivity}
\end{equation}
where $E_{\chib\chi}$ is the energy of the $\bar{\chi}\chi$ pair, the average is taken over a thermal pion spectrum, and we have neglected the initial proton momenta. The factor $(1 - f_n)$ accounts for Pauli blocking of the final neutron.  The neutrons are mildly degenerate, and blocking therefore reduces the rate.

For the core, we use the standard conditions of Ref.~\cite{RaffeltReview}: temperature $T = 30$~MeV and density $\rho = 3 \times 10^{14}~{\rm g~cm^{-3}}$. We take the number of negative pions per baryon, $Y_\pi\simeq 0.031$, and the proton fraction, $Y_p\simeq 0.13$, from the calculation of Ref.~\cite{ForeReddy} (for matter in equilibrium at the above temperature and density).  These values are consistent with the pion abundances used to calculate axion emission~\cite{Carenza:2020cis}. 

For simplicity we neglect production via nucleon bremsstrahlung and emission due to absorption of the less abundant $\pi^0$ and $\pi^+$. We also neglect the coupling of the mediator to pions, which would enable additional production channels. Such a coupling would be expected from the underlying quark or gluon operators, but is not uniquely specified by the operator in Eq.~(\ref{eq:operator}).

We note that the DM pairs can be produced with invariant masses up to $\sim 340$ MeV.  Therefore the effective interaction of Eq.~(\ref{eq:operator}) is expected to provide a good description if the mediator is heavier than $\sim$1~GeV.  For lighter mediators, the effective description breaks down. However, in this regime the mediator itself would be produced and thus bounds on the scalar could be applied~\cite{DevMohapatraZhang, Joseph2026, HardySokolovStubbs,AvisKozar:2026lzi}.


\section{Constraints from SN1987A}
\label{sec:results}

The observed duration of the SN1987A neutrino burst requires that any new energy-loss channel satisfies $\epsilon \lesssim 10^{19}~{\rm erg~g^{-1}~s^{-1}}$, for the core conditions given above~\cite{RaffeltBook, RaffeltReview}.  Applying this to Eq.~(\ref{eq:emissivity}) we compute an upper bound on the cross section, shown in Fig.~\ref{fig:limits}.  For $m_\chi \lesssim 10$~MeV, the constraint on the coupling is independent of mass:
\begin{equation}
f_N \lesssim 1.7 \times 10^{-7}~{\rm GeV^{-2}},
\label{eq:fNbound}
\end{equation}
or, interpreted as a cutoff scale, $\Lambda \equiv f_N^{-1/2} \gtrsim 2.4$~TeV.  This gives a spin-independent direct-detection cross section of
\begin{equation}
\sigSI \lesssim 4 \times 10^{-48}~{\rm cm^2} \left( \frac{m_\chi}{\rm MeV} \right)^2.
\label{eq:sigbound}
\end{equation}
This explains the scaling of the lower edge of the excluded band in Fig.~\ref{fig:limits} at light masses.  For heavier DM the bound weakens, because fewer pions have enough energy to make a pair, eventually disappearing above $m_\chi \simeq 170$~MeV. At larger masses, the DM is radiated with lower average kinetic energy. For masses above $\sim30$ MeV, gravitational trapping may become an important consideration and require a more detailed treatment.

The cooling bound can only apply if the pairs escape the proto-neutron star.  At the bound of Eq.~(\ref{eq:fNbound}), the mean free path of $\chi$ for scattering with nucleons is $\simeq$3~km, smaller than the $\simeq$10~km core.  The DM will therefore scatter a few times on its way out, but we expect it will still rapidly escape.  At sufficiently large couplings the DM pairs become trapped and form a thermal population in the core.  However, they continue to transport energy more efficiently than neutrinos as long as they interact less strongly than neutrinos do~\cite{RaffeltReview, FayetHooperSigl}.

To estimate the cross section where the pairs become trapped, we find the coupling where the mean free path of $\chi$ equals that of a neutrino, $\lambda_\chi = \lambda_\nu$.  For a $\chi$ of momentum $p$, the cross section for scattering with a nucleon is $\hat{\sigma}_{\chi N} = f_N^2 \left( \tfrac{2}{3} p^2 + m_\chi^2 \right) / \pi$. Equating this with the neutrino-nucleon cross section at an energy of $3T$ gives $f_N \simeq 1.7 \times 10^{-5}~{\rm GeV^{-2}}$.  This corresponds to
\begin{equation}
\sigSI \simeq 4 \times 10^{-44}~{\rm cm^2} \left( \frac{m_\chi}{\rm MeV} \right)^2.
\label{eq:upper}
\end{equation}
This criteria is used for the dashed upper edge in Fig.~\ref{fig:limits}.  A more complete treatment would compute the optical depth, or follow the diffusion of DM through a realistic profile of the proto-neutron star~\cite{ChangEssigMcDermott, DeRocco:2019jti}.

In Fig.~\ref{fig:limits}, our result is compared with those of Ref.~\cite{CoxDolanWood} (quark-coupled Dirac fermion case). We find the upper edge of our bound is a factor of a few below their kaon-decay bound, leaving a narrow strip between them, making these constraints complementary to each other. We note this strip may be reduced or eliminated with a more complete treatment of the trapping regime.

Hadronic loops can induce the process $\gamma\gamma \rightarrow \chib\chi$, producing an irreducible abundance of DM in the early universe~\cite{CoxDolanWood}. The dotted grey line in Fig.~\ref{fig:limits} shows where this accounts for all of the DM if the reheating temperature were $T_{\rm RH} = 10$~MeV (close to the lowest allowed value~\cite{Barbieri:2025moq}). In the region above this curve, freeze-in produces a dark matter abundance larger than the observed relic density, so this region is excluded. At $T_{\rm RH} = 10$ MeV, the freeze-in line skirts our excluded region at $m_\chi \sim 15$~MeV.  For higher reheating temperatures the required cross section is even smaller. Therefore, as the reheating temperature is increased, our constraints will apply to an increasingly wide mass range of hadronically coupled freeze-in DM.


\section{Conclusions and Outlook}
\label{sec:conclusion}

We have shown that a generic interaction which allows DM-nucleon scattering implies that a supernova core can radiate light DM. This fact enables SN1987A to set the strongest constraints on the spin-independent scattering of MeV-scale DM with nucleons.  Using only the leading process and standard supernova inputs, we can reach cross sections down to $\sigSI \gtrsim 4 \times 10^{-48} \, (m_\chi/{\rm MeV})^2~{\rm cm^2}$ for a Dirac fermion coupled to nucleons via a heavy scalar mediator.  These cross sections and masses are far below what any future direct-detection experiment can reach.

Our constraint is bounded from above due to the trapping of the produced dark matter. In this region other complementary constraints apply, such as from Kaon decay.  Together they leave little room for a light Dirac fermion that scatters with nucleons through a heavy scalar, and constrain its production by freeze-in over a range of masses and reheating temperatures.

In this work we have focused on presenting a simple, conservative and model-independent constraint.  A more complete treatment including additional production channels will depend on whether the DM couples to quarks or gluons. Systematically treating the hadronic physics and including a general set of DM interactions (vector, axial-vector, and pseudoscalar operators) is left to future work.  Lastly, a more detailed treatment of the supernova will allow for a stronger constraint, especially along the upper trapping edge.


\section*{Acknowledgements}

The author is grateful for helpful discussions with Peter Cox, Nicole Bell and Michael Verde. This work was supported by the ARC Centre of Excellence for Dark Matter Particle Physics, CE200100008. The author used Claude Fable 5.2 and Opus 5.5 for code development, literature searches, and as a proofreading aid. The author takes full responsibility for the content of this work.


\bibliography{sn1987a_minimal}

\end{document}